# Deterministic Description of Shot-to-Shot Fluctuations and Drifts in a 1 Hz Laser-Driven Multi-Species Ion Source

**Michael Bachhammer[a] *, X. Chen[a], L. Doyle[a], S. Gerlach[a], L. Gwinner[a], L. R. He[a], J. Liese[a], T. Pohle[a], A. Praßelsperger[a], A.-K. Schmidt[a], F. Schweiger[a], J. Schreiber[a]**

[a] Faculty of Physics, Ludwig-Maximilians-Universität München,
Am Coulombwall 1, Garching, Germany

* Corresponding Author: M.Bachhammer@physik.uni-muenchen.de

## ABSTRACT

Laser-driven ion acceleration in a plasma delivers ultrashort, multi-species ion bunches that are accelerated over micrometre scales. However, these bunches exhibit pronounced shot-to-shot fluctuations, which pose a major limitation for practical applications. The origin of these fluctuations remains unclear, largely owing to the limited shot numbers and the highly nonlinear nature of laser–plasma interactions. Here, we report on the continuous operation and production of multi-species ion bunches from a liquid leaf target for 1300 consecutive shots at 1 Hz driven by Petawatt-class laser pulses. Protons with energies exceeding 43.9 MeV are detected in parallel with fully ionised carbon and oxygen ions at 12.2 MeV/u and 11.3 MeV/u, respectively. The combination of high statistics and operational stability of the ion source enables identification and quantification of correlations between experimental observables and the shot-resolved spectral ion signal. This reveals that the majority of the signal variation can be explained by only five observables. Shot-to-shot fluctuations follow laser pulse energy, defocus and vertical astigmatism, whereas slow drifts are tracked by the centroid of the specularly reflected second harmonic, consistent with an angular drift of the ion emission. After calibration on 450 shots, a multiple linear regression model based on these observables is able to predict the measured ion signal for the remaining 850 shots with $R^2 = 0.59$. Since all inputs are recorded non-invasively on every shot, the model serves as a virtual diagnostic of the locally sampled ion spectrum and sheds light on a potential route towards a more reproducible laser-plasma interaction through closed-loop stabilisation.

## I. INTRODUCTION

Laser-driven ion sources deliver energetic particle bunches with a unique combination of properties, including ultra-high instantaneous dose rates, a broad exponential energy spectrum and the simultaneous emission of multiple particle species [1]. These characteristics make them a complementary tool to conventional radiofrequency accelerators, with prospective applications in fields such as radiotherapy [2,3] or inertial confinement fusion [4,5]. For many of these applications, laser-driven ion sources are required to operate in an accelerator-like fashion, delivering a dose deposition that is stable, reproducible, and predictable. This requirement shifts the relevant figure of merit away from the maximum achievable cutoff energy, the quantity most prominently reported to date, towards the differential particle number per energy interval and solid angle, $d^2N/dEd\Omega$, that is reliably delivered in every single bunch at the energies relevant to the application. Meeting this requirement is challenging because laser-driven ion acceleration is a highly nonlinear, multi-dimensional process in which small changes of the input parameters produce substantially different outputs. Part of this sensitivity stems from the fact that the laser first transfers energy to electrons, which in turn establish a charge-separation field that accelerates the ions. This two-step coupling and the absence of an attractive, stable acceleration structure make the final ion energies sensitive to minor fluctuations of the laser and target conditions [6], which translate into shot-to-shot variations of the accelerated bunch properties.

Ion acceleration experiments have largely been limited to a small number of shots due to target-rate constraints. Considerable progress has been made in this direction with tape drives [7,8], ambient-temperature liquid jets and sheets [9–11], and cryogenic hydrogen jets [12], all of which provide a continuously renewed interaction medium. However, these studies remain limited either to cut-off energies below 10 MeV or to small ensembles of shots that were not acquired consecutively, reflecting the difficulty of maintaining a reproducible target state under repeated high-intensity irradiation. Where optimisation has been demonstrated, it has identified favourable working points of the accelerator, but it has not provided a predictive relation between the input parameters of a given shot and the properties of the corresponding ion bunch. An ion source that combines application-relevant energies, reproducible operation over large shot ensembles, and bunch properties that can be quantitatively related to simultaneously recorded laser and interaction observables has not yet been demonstrated. For laser-plasma-accelerated electrons, continuous operation over 100,000 consecutive shots at 1 Hz has enabled the identification of the dominant sources of energy variability [13]. Building on these results, machine-learning-based optimisation and control of individual electron bunches have been achieved [14].

In this work, we demonstrate reproducible laser-driven ion acceleration from a liquid leaf target at a repetition rate of 1 Hz, which is sustained over 1300 consecutive shots. The source delivers protons with energies exceeding 43.9 MeV, together with fully ionised carbon and oxygen ions. We identify a compact set of laser parameters and optical interaction observables that explain both rapid fluctuations and slow drifts in the locally sampled proton spectrum. After calibration on a limited subset of shots, a linear regression model can reconstruct the measured spectral signal for subsequent shots with useful accuracy. This predictive relationship therefore provides quantitative insight into the underlying laser-plasma interaction and builds the basis for its active control.

# II. METHODS

The experiments were performed at the laser-ion acceleration (LION) beamline at the Centre for Advanced Laser Applications (CALA) in Garching, Germany. The beamline has been developed for continuous operation at 1 Hz, combining a self-replenishing liquid target with on-shot diagnostics for both the drive laser and the accelerated ion bunch. All of the devices are integrated in a TANGO Controls-based software infrastructure [15], which enables the operation at 1 Hz as well as parallel, shot-synchronised data acquisition. An overview of the setup is shown in Figure 1 (a).

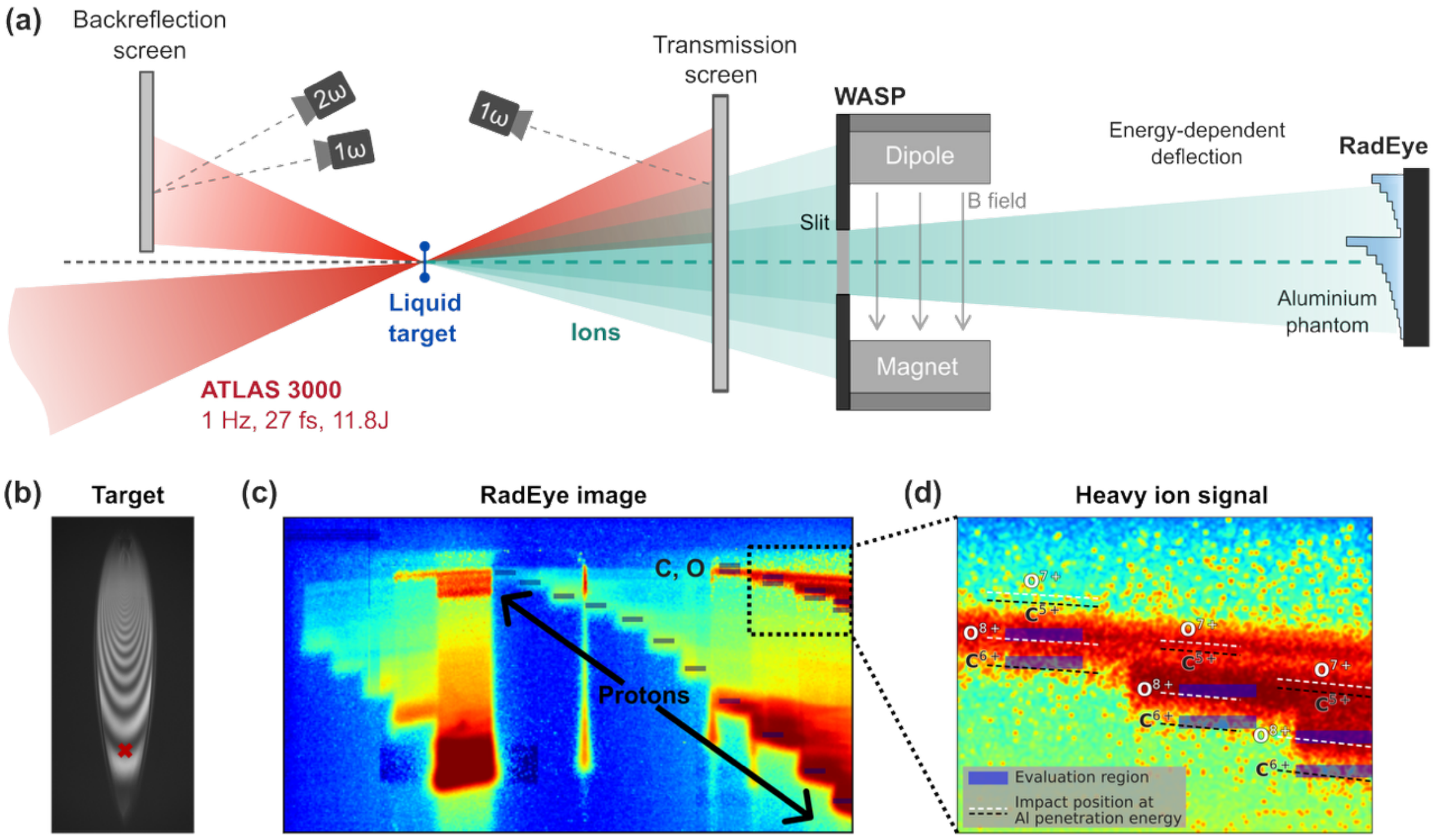

*Figure 1: Schematic overview of the experimental setup in top view, not to scale. (a) The ATLAS laser is focused onto the liquid leaf target, with the laser impact position marked by a red cross in the interferogram (b), which maps the thickness profile of the leaf. Both the transmitted and backreflected laser light are recorded by multiple cameras on separate screens. The accelerated particle spray passes through a gap in the transmission screen. Behind the screen, a 5 cm wide and 200 µm high slit selects a (horizontal) fan beam, which enters the wide-angle spectrometer (WASP). The magnetic dipole field disperses the fan beam vertically. The resulting two-dimensional angular-magnetic rigidity (horizontal-vertical) distribution is mapped on vertical aluminium stripes of varying thickness in front of a CMOS sensor (RadEye) that registers particle fluence. An example RadEye image (c) shows the step-like structure of the signal due to the aluminium phantom as well as the evaluation regions (blue bins) used to calculate the differential particle number. The heavy ion signal is shown in more detail in (d) and displays the impact position of heavy ions in different charge states at the energy necessary to penetrate the aluminium phantom with respect to the evaluation bins.*

## A. Drive laser and beam transport

The beamline is fed by the Advanced Titanium:Sapphire Laser ATLAS-3000, which provides laser pulses with a central wavelength of 800 nm at a repetition rate of 1 Hz. For this campaign, laser pulses with a pulse duration of 27 ± 1 fs (FWHM) and pulse energies of 19.3 ± 0.1 J before compression were used. Due to losses in the compressor and the beam delivery system, the energy on target is reduced to approximately 11.8 ± 0.4 J. This beamline transmission was calibrated at lower pulse energies and a reduced beam diameter. In the LION chamber, the s-polarised beam is focused to a focal spot size of 5.2 ± 0.1 µm FWHM over a distance of 1.5 m by an f/5 off-axis parabolic mirror. The beam impinges on the target at a 6.8-degree angle of incidence.

## B. Liquid leaf target

The target is a free-flowing liquid leaf formed by the collision of two cylindrical jets, each 50 ± 3 μm in diameter, operated at a flow rate of 1.90 ± 0.02 ml/min. The collision produces a chain of mutually orthogonal leaves, each consisting of a thick rim, whose thickness is comparable to the jet diameter, spanning a micrometre-thin sheet in between. Owing to the continuous liquid flow, the target is fully replenished within milliseconds after each laser shot, thereby imposing no limitation on the repetition rate. The laser is focused onto the first leaf of the chain, which measures approximately 3 mm in length and up to 0.6mm in width. The thin-film interference pattern in Figure 1 (b) provides a relative thickness map of the target, where each fringe traces a contour of constant thickness. On the central axis, the leaf thickness is inversely proportional to the distance from the collision point of the two jets [16], so that the target thickness at the interaction point can be chosen by translating the vertical position of the nozzle assembly. White-light interferometry yields a thickness of 1.74 ± 0.06 μm at the shot position, where the uncertainty results from the finite spot size of the white-light source. The individual nozzles are motorised, enabling fine adjustment of the collision point. Moreover, the complete target assembly is mounted on a six-axis hexapod, which allows the interaction point to be positioned with micrometre precision. The positioning and orientation are finally verified by a HeNe pilot laser focused onto the leaf, whose specular reflection is held at a fixed position on a backreflection screen.

The liquid is a mixture of water and isopropanol with a mass ratio of 90:10. Since the admixture of isopropanol substantially increases the size of the leaf, at the cost of a higher vapour pressure and correspondingly stronger evaporation, the chosen ratio represents a tradeoff between leaf size and gas load. Due to the strong evaporation of the liquid in vacuum, the chamber background pressure settles at around $2 \times 10^{-3}$ mbar during operation. Downstream of the first leaf, the liquid is collected and extracted from the vacuum chamber using a dedicated drainage and pumping system.

## C. Ion diagnostics

The ion bunch generated in the laser-target interaction is characterised using a wide-angle spectrometer (WASP), consisting of a 5 cm wide and 200 μm high entrance slit followed by a 0.2 T dipole magnet. Ions passing through the slit are dispersed by the magnetic field according to their magnetic rigidity $R = B \cdot r = \frac{p}{q}$, where $B$ denotes the magnetic field strength, $r$ the Larmor radius, $p$ the ion’s momentum and $q$ its electrical charge. Ions with the same magnetic rigidity $R$ will therefore follow the same trajectory, irrespective of their individual mass and charge differences. Behind the dipole magnet, the ions drift towards the RadEye detector [17], which comprises four complementary metal-oxide-semiconductor (CMOS) sensors positioned side by side. These sensors are single-particle sensitive with a linear response to the number of ions impinging on a single pixel. With a total size of 5 cm x 10 cm (1024 x 2048 pixels), the detector samples a 3.5 degree section of the ion cone along the horizontal slit. The RadEye is covered by an aluminium phantom consisting of stripes with thicknesses ranging from 0.1 to 8.1 mm. Ions are registered only if their energy is sufficient to penetrate the phantom to the sensors' active layer, corresponding to proton energies between 3.7 and 42.1 MeV. In combination with the energy-dependent deflection in the dipole field, this leads to the step-like structure of the ion signal shown in Figure 1 (c), from which the differential particle number per energy interval and solid angle $d^2N/dEd\Omega$ is retrieved on every shot. For this purpose, a fixed evaluation region (blue bin) is placed just above each step in the RadEye image, as shown in Figure 1 (c). Each evaluation region spans 9 x 60 pixels. The bin height of 9 pixels corresponds to the projection of the entrance slit onto the RadEye detector and therefore sets the energy resolution limit. Since the magnetic field dispersion decreases with increasing ion energy, the absolute energy resolution degrades at higher energies. The width of 60 pixels corresponds to the width of the aluminium stripes. The energy deposited in the evaluation region $k$ is obtained from the integrated detector signal $S_k$ by using the calibration factor $\eta$ determined in reference [17]. Since the energy loss distribution function for the attenuated ions in the evaluation regions is nearly Gaussian [18], the number of ions impinging in this region can be inferred by dividing the total deposited energy $S_k/\eta$ by the mean deposited energy $\bar{\varepsilon}_k$ of a single ion in the sensor’s active layer. This mean energy $\bar{\varepsilon}_k$ is calculated from tabulated stopping-power data [19,20]. For the evaluation region $k$ with energy width $\Delta E_k$ and solid angle $\Delta\Omega$ , the differential particle number is therefore approximated by

$$\frac{d^2N}{dE\ d\Omega}(k) = \frac{S_k}{\eta\ \bar{\varepsilon}_k\ \Delta E_k\ \Delta\Omega}\ .$$

Alongside the protons, heavier ion species such as carbon and oxygen in various charge states are also accelerated. At equal velocity, these ions have a higher magnetic rigidity $R$ than protons and are therefore deflected less strongly in the dipole field. Since the electronic stopping power scales with the square of the effective charge, $dE/dx \propto Z_{eff}^2$, the heavy ions produce a measurable signal only behind the four thinnest aluminium stripes as shown in Figure 1 (c). Integrating over the energy loss, the range $d$ in a given material then scales as $d \propto M/Z_{eff}^2$, where $M$ is the ion mass [21]. For carbon and oxygen ions with energies above a few MeV/u, $Z_{eff}$ approaches their atomic number Z such that the stopping power exceeds that of protons of the same velocity by factors of up to 36 (carbon) and 64 (oxygen), and the range is shortened by a factor of approximately 3 (carbon) and 4 (oxygen). These scalings hold irrespective of the initial charge state, since ions in matter rapidly adopt the effective charge corresponding to their velocity. Combined with the dispersion of the dipole, the range scaling allows us to distinguish carbon from oxygen ions and suppresses contributions from lower charge states: $C^{6+}$ and $O^{8+}$ ions share the same charge-to-mass ratio and therefore impinge on the same position on the RadEye detector at equal velocity. However, due to the range scaling, carbon ions still penetrate an aluminium stripe where oxygen ions are already stopped. Hence, the oxygen ions require higher energies to be detected in the same stripe, corresponding to a higher magnetic rigidity and weaker deflection in the dipole field. The dashed lines in Figure 1 (d) mark the lowest position on the detector at which the ions of different charge states are energetic enough to penetrate the aluminium phantom. Ions of this charge state can only be detected above the respective line. Consequently, only $C^{6+}$ ions can be detected in the (lower) carbon evaluation bins, while $O^{8+}$ ions are registered in the (upper) oxygen evaluation bins. More energetic $C^{6+}$ ions are, in principle, also contributing to these oxygen bins, but this contribution is suppressed by the roughly tenfold lower fraction of carbon atoms in the liquid mixture. Ions in lower charge states, such as $C^{5+}$ and $O^{7+}$, have a higher magnetic rigidity than fully stripped ions at the same energy and are deflected less strongly. Those energetic enough to penetrate the phantom therefore impinge several bin heights (tens of pixels) farther up (see Figure 1 (d)), outside the blue evaluation bins. Conversely, at the positions of the blue evaluation bins, they would carry too little energy to penetrate the phantom.

## D. Optimisation of working point and parameter overview

As part of the day-to-day experimental routine, the ion source is tuned to a favourable working point by means of one-dimensional parameter scans. The scanned parameters are the target thickness, the target position along the laser propagation axis (defocus), and the second- and third-order dispersion of the spectral phase, which determine the temporal pulse shape. The spectral phase is scanned with an acousto-optic programmable dispersive filter (Dazzler) [22] starting from the shortest pulse duration determined with a self-referenced spectral interferometer (Wizzler) [23]. Each scan identifies a parameter setting that optimises the differential particle number. The defocus scan is shown as an example in the Supplementary Material. This procedure does not necessarily optimise the signal globally, but it provides a sensible working point for the 1 Hz study.

Alongside the ion signal recorded with the RadEye detector, several laser parameters and interaction observables are monitored on every laser shot. The laser parameters comprise the pulse energy, beam profile, spectrum and wavefront, which are measured before the compressor. The laser-target interaction is indirectly monitored via the spatial profiles of the transmitted and specularly reflected laser light. As shown in Figure 1 (a), the transmitted light is recorded at the fundamental wavelength ($1\omega$), while the reflected light is captured at the fundamental and its second harmonic ($2\omega$).

## E. Parametrisation of differential particle number

Although the underlying acceleration dynamics are highly non-linear, our working assumption is that the shot-to-shot variations of the ion signal can in principle be traced back to a finite set of measurable laser and interaction observables. We therefore describe the measured differential particle number as an unknown function of these observables using a multiple linear regression model based on ordinary least squares. To account for the exponential energy spectrum of the laser-accelerated ion bunches, this regression is performed on the logarithm of the differential particle number. Consequently, the dependent variable $\ln(d^2N/dEd\Omega)$ is modelled as a first-order Taylor expansion in the independent variables $x_i$ about their mean values $\bar{x}_i$:

$$f_{E_{kin}}(x_i) = \ln\left(\frac{d^2N}{dE\, d\Omega}\right)(E_{kin}) = \beta_0 + \sum_i \beta_i\,(x_i - \bar{x}_i) \qquad (1)$$

The coefficient $\beta_0$ denotes the mean logarithmic differential particle number, while the coefficients $\beta_i$ are obtained from multiple linear regression and approximate the partial derivatives $\frac{\partial f_{E_{kin}}}{\partial x_i}$. Ultimately, this approach aims to identify which of the co-registered and co-measured observables are necessary and sufficient to reproduce the differential particle yields at a given kinetic energy $E_{kin}$.

## III. RESULTS

The LION beamline is operated without interruption for 1300 consecutive shots at a repetition rate of 1 Hz, with the laser and target parameters held at the working point identified above. Figure 2 shows the differential particle number in the evaluation regions over the full run.

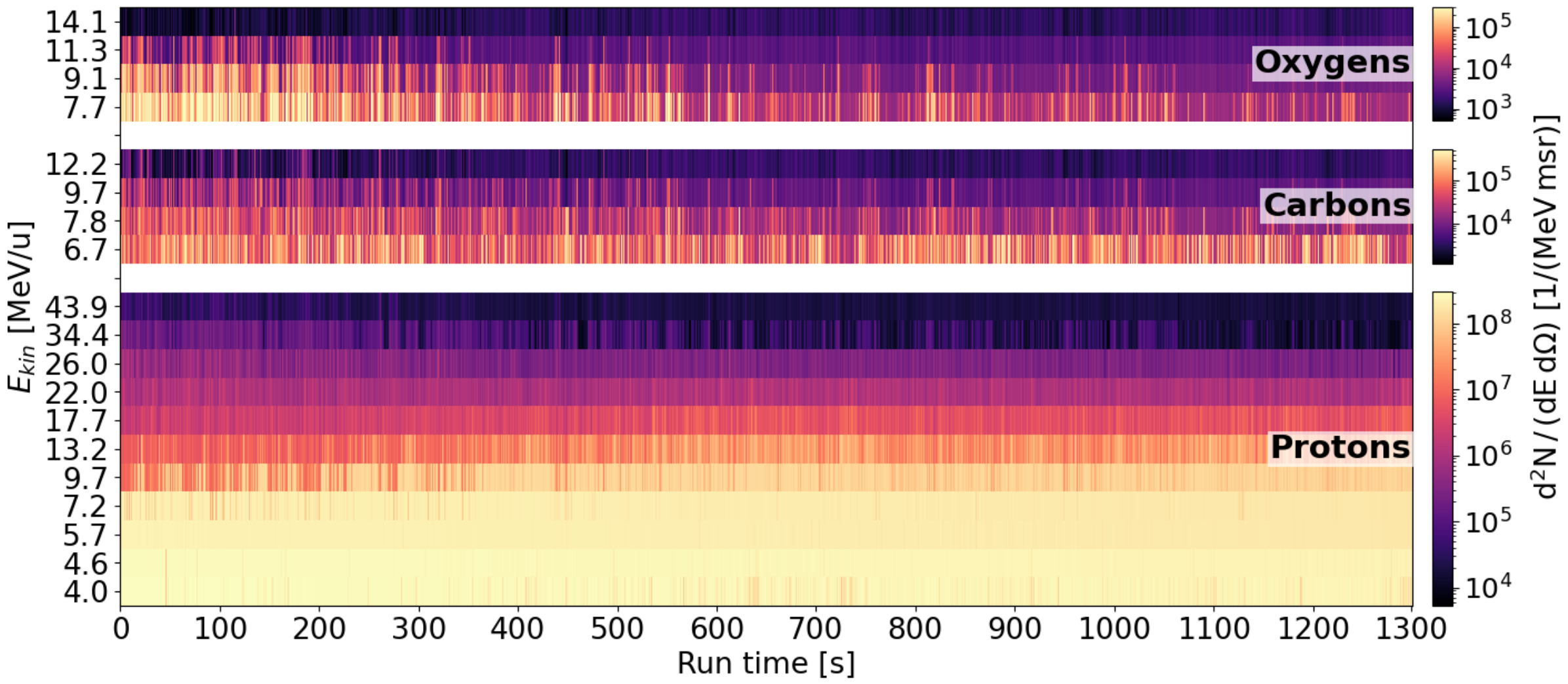

*Figure 2: Continuous operation of the LION beamline. The differential ion spectra of protons, carbon and oxygen ions are displayed for 1300 consecutive shots at a 1 Hz repetition rate. Each row corresponds to a single evaluation bin and is labelled by the average kinetic energy. Each line represents a single shot.*

Protons, carbon and oxygen ions are accelerated simultaneously from the liquid leaf target and are recorded in parallel on every shot. Each row corresponds to a single evaluation bin and is labelled by the kinetic particle energy of the respective ion species impinging on it. At the beginning, protons with maximum energies of 43.9 MeV, together with fully ionised carbon and oxygen ions with 12.2 MeV/u and 11.3 MeV/u, are detected. The differential particle numbers for these high-energy protons and heavy ions decrease over time, while the intermediate-energy bins show rather constant ion signals throughout the entire run. At 22.0 MeV, the differential proton number fluctuates by only 36.7 % (relative standard deviation) around a mean of $1.1 \cdot 10^6\ \mathrm{MeV}^{-1}\ \mathrm{msr}^{-1}$ and shows no systematic trend over more than 20 minutes of uninterrupted operation. While shot-to-shot stability has previously been characterised for lower-energy proton bunches [10,11], comparable quantification exceeding 20 MeV and sustained over more than 1000 consecutive shots at 1 Hz has not been reported so far. For even lower-energy particles, a slight increase in the differential particle number is observed. The proton energy bins from 4.0 to 7.2 MeV are saturated over the complete measurement period and are not considered in the data analysis.

The high statistics enabled by the liquid target, hence, reveal two types of variation. On the one hand, the ion signals exhibit rapid shot-to-shot fluctuations and on the other hand, a gradual drift over the course of the run, especially for the most energetic ions. A quantitative analysis of both contributions requires an evaluation bin that is sensitive to this drift while remaining above the detector noise level over the complete run. The evaluation region at 34.4 ± 1.0 MeV fulfils both criteria, as it is located close to the cut-off energy and is resolvable throughout the full 1300-shot series. Figure 3 (a) depicts the measured differential particle number in this evaluation region, with individual shots shown as semi-transparent grey dots and the 20-second rolling average as a solid black line. Mapping the correlations between the ion signal and the drive laser reveals that three laser parameters, namely (i) the laser pulse energy, (ii) defocus, and (iii) vertical astigmatism, are sufficient to explain the majority of observed shot-to-shot fluctuations. Building the regression model in equation (1) with these input parameters and fitting its coefficients to the first 300 shots only (yellow-shaded region) yields the blue line in Figure 3 (a). The model predicts the differential particle number in this evaluation region over the entire 1300-shot series and tracks the shot-to-shot variability of the measured signal, particularly its local maxima and minima. Although the measured signal begins to decrease within the fitting window, the regression model does not capture this systematic decline. Since none of the three input parameters shows a systematic trend over the course of the run, this suggests that these laser parameters can be made responsible for shot-to-shot fluctuations but cannot account for the observed decrease of the signal.

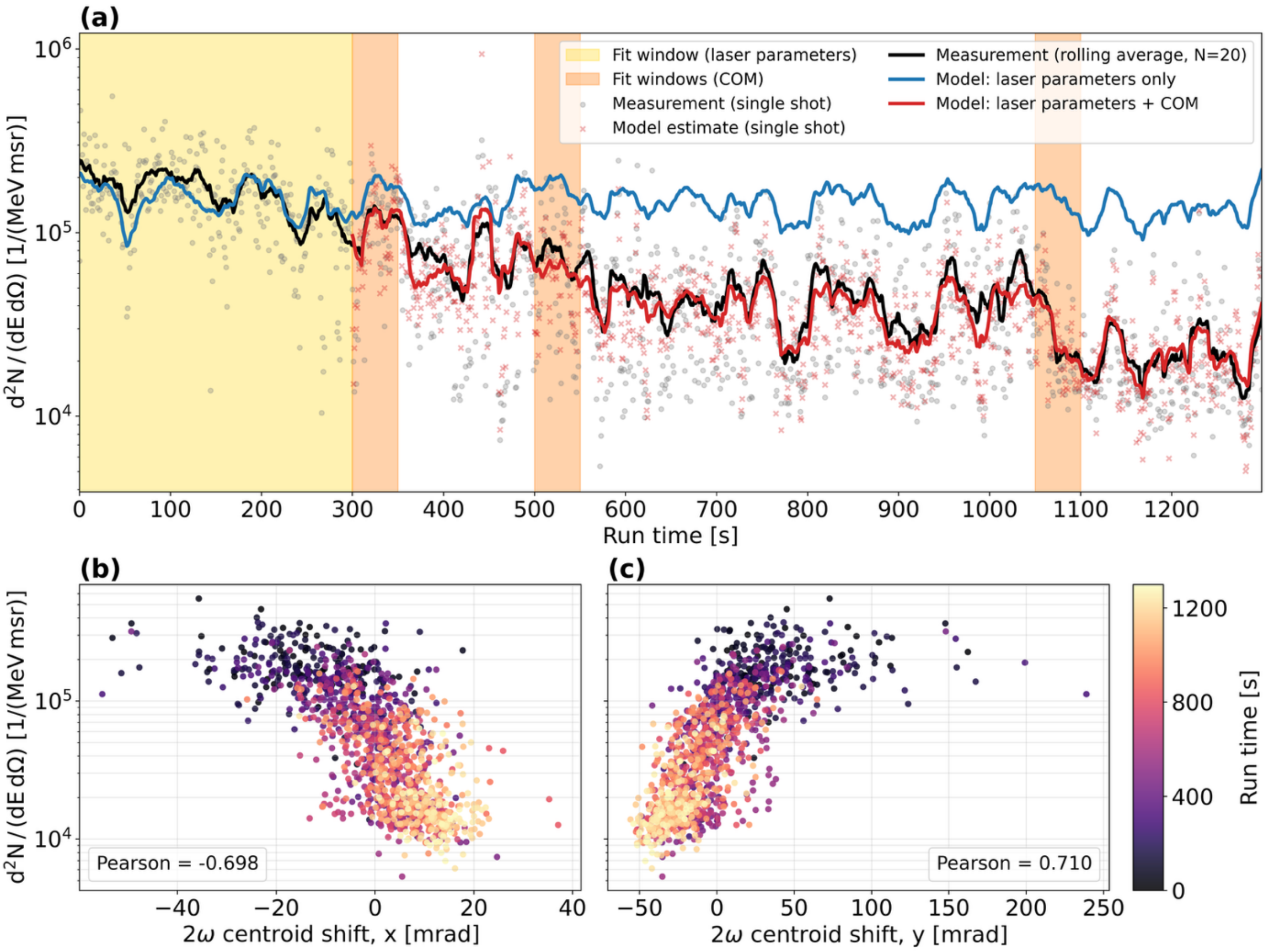

*Figure 3: Multiple linear regression model. (a) The differential particle number of protons with a mean energy of 34.4 MeV is extracted from the data presented in Figure 2 and compared to two different model estimates. Single-shot measurements (grey dots) and model estimates (red crosses) are shown together with the 20-shot rolling averages of the measurement (black line), the laser-parameter model (blue line) and the model including centroid corrections (red line). The fit windows are shaded in yellow (laser parameters) and orange (centroid coefficients). Panels (b) and (c) display the correlation of the differential particle number of the 34.4 MeV evaluation region with the vertical and horizontal centroid of the specularly reflected second harmonic. The run time is encoded in the colour of the data points, highlighting the drift of the centroid over the course of the run.*

The backscatter diagnostics provide additional shot-resolved information on the interaction. In particular, the vertical (x) and horizontal (y) centroid position of the specularly reflected second harmonic show a strong correlation (Pearson $r \approx \pm 0.7$) to the differential particle number measured in the 34.4 MeV evaluation bin. These correlations are displayed in Figure 3 (b) and (c), with the run time encoded in the colour of the individual data points. Extending the regression model by adding correction terms for the centroid of the second harmonic yields the red line in Figure 3 (a). These correction terms introduce two additional coefficients $\beta_i$ (and a constant offset) as in equation (1), which are fitted on the residuals of the laser model over a 50 s interval immediately following the fitting window for the laser parameters. As the dependence of the ion signal on the centroid position changes over the course of the run, the coefficients are re-estimated at later times, with the respective fitting windows marked in orange. With these corrections, the model follows both the shot-to-shot fluctuations and the gradual decrease in the measured signal across the remaining 850 shots, none of which are included in the fit. For these shots, 68% (95%) of the single-shot estimates for the differential particle number lie within a factor of 1.7 (2.7) of the measurement, corresponding to a coefficient of determination $R^2 = 0.59$ in $\ln(d^2N/dEd\Omega)$. For the 20-second rolling average, the model prediction follows the measured trend with $R^2 = 0.87$ and 68% (95%) of the smoothed values lie within a factor of 1.18 (1.41) of the measurement. This accuracy is maintained despite the more than one order-of-magnitude variation of the signal across the run. The coefficient of determination indicates that only 5 observables account for 59% of the observed variability in this highly nonlinear acceleration process. The remaining 41% comprise measurement noise, the linear approximation of the acceleration process, as well as the contribution of observables not included in the model. Adding more measured observables to the model did not improve the coefficient of determination, suggesting that the missing information is contained in quantities that were not recorded in parallel. Plausible candidates are the temporal shape and contrast of the laser pulse, which could not be monitored at 1 Hz and were therefore not considered in the regression model.

# IV. DISCUSSION AND CONCLUSION

The continuous operation of the laser-driven ion source, combined with the regression model, shows that the bulk of the observed shot-to-shot fluctuations and drifts can be quantitatively explained by five simultaneously recorded laser and interaction observables. These observables are divided into two groups. The first one comprises laser pulse energy, defocus and vertical astigmatism, which describe the laser pulse before it interacts with the target and can be actively tuned during the experiment. All three of them act on the on-target laser intensity, which is known to influence the accelerating field gradients and therefore the spectrum of accelerated ions [24,25]. The second group consists of the vertical and horizontal centroid positions of the specularly reflected second-harmonic light. Unlike the first group, this signal is a product of the laser-plasma interaction and depends on both the laser pointing and the orientation of the target surface. While the first group captures the majority of shot-to-shot fluctuations in the recorded ion signals, this second group accounts for the overall reduction of the ion signal in the regression model. This observation is consistent with an increasingly incomplete sampling of the ion emission cone by the spectrometer due to an angular drift of the ion bunch relative to the narrow spectrometer acceptance. Ions accelerated from µm-thick targets are emitted in conical beams around the target normal, with an opening angle that decreases with increasing ion energy [26,27]. For water sheets, even lower divergences than for solid sheet targets have recently been reported, owing to plasma collimation in the surrounding vapour [11]. Therefore, regardless of the exact conditions, it can be expected that a slow angular drift in the emission direction will affect the detection of the highest-energy particles first and most strongly. Radiochromic film (RCF) measurements in this experimental configuration confirm the energy-dependent opening angle and yield a rough estimate of 100 mrad for protons at around 30 MeV. In contrast, the evaluation regions of the spectrometer define an acceptance angle of 0.23 mrad vertically and 1.69 mrad horizontally, so that only a small fraction of the ion cone is sampled. Because a target rotation by an angle $\delta$ shifts the specularly reflected light by $2\delta$, the centroid drift in Figure 3 (b) and (c) implies an angular drift of the ion emission direction of several tens of mrad. This amounts to a considerable fraction of the cone’s opening angle and moves the narrow spectrometer acceptance towards the edge of the emission cone. In Figure 3 (b) and (c), the correlation between centroid position and ion signal is initially flat and becomes steeper over time. This is the behaviour expected for a narrow spectrometer acceptance that samples the angular profile of the ion emission cone. Close to the cone axis, the signal depends only weakly on the pointing, while on the flank it changes rapidly. A linear model can only approximate this behaviour over a limited range. The model therefore remained predictive as long as the slope of the correlation was constant, and had to be refitted twice when the slope changed.

Although the regression model is trained on only 450 of the 1300 shots, it outperforms baseline models such as the last measured value or the 20-second rolling mean, which are continuously updated over all 1300 shots. On the 850 shots outside the fit windows, the model reaches $R^2 = 0.59$, while the baselines reach 0.16 and 0.07. Adding the laser parameters to the rolling mean raises $R^2$ from 0.07 to 0.46. The laser parameters must therefore carry shot-to-shot information that is not contained in the preceding measurements. Note that the $R^2$ value is still smaller than that of the full regression model. The centroid drift therefore contains information beyond the slow trend, which is consistent with a physical origin of the decrease. However, the applicability of the regression model depends on the ion energy and species in the respective evaluation region. For protons, the model performs best at high energies. Towards lower energies, the correlations between the input observables and the logarithm of the differential particle number weaken. The lower sensitivity of the ion signal to intensity changes at these energies is, for example, visible in the defocus scan in the Supplementary Material. A larger opening angle of the emission cone further reduces the susceptibility of the signal to a pointing drift. The heavy ion signals are also reproduced by the regression model, but with lower accuracy. The lower accuracy is attributed to saturation effects in the RadEye detector, as heavy ions deposit up to two orders of magnitude more energy per ion in the detector pixels than protons do. As a result, two to three carbon or oxygen ions are sufficient to saturate a single pixel, challenging a quantitative detector result.

In conclusion, we demonstrated multi-species ion acceleration at 1 Hz over 1300 consecutive shots from a liquid leaf target in the LION beamline at CALA. This continuous operation, which was enabled by the reliable performance of the target system under high-power laser illumination, provided sufficient statistics to disentangle rapid shot-to-shot fluctuations from a slow drift in the locally sampled ion signal over the course of the run. Two kinds of correlations were identified. On the shot-to-shot scale, the ion signal follows the laser pulse energy, defocus and vertical astigmatism. The slow drift, in contrast, follows the position of the specularly reflected second harmonic light. This suggests that the locally sampled spectral fluence decreases because the ion emission drifts across the narrow spectrometer acceptance, while the total ion yield does not necessarily degrade. With five non-invasively measured observables and a training set of 450 shots, our linear regression model accounts for 59 % of the variability in $\ln(d^2N/dEd\Omega)$ across the remaining 850 shots, while the signal itself varies by more than one order of magnitude over the run. Since the model attributes the slow drift to the orientation of the target and the fast fluctuations to the laser parameters, stabilisation of these quantities is expected to eliminate the drift and suppress residual shot-to-shot fluctuations. By identifying the origin of the signal variations, this work constitutes an important step towards the application-oriented use of laser-driven ion sources with predictable and reliable outputs.

# SUPPLEMENTARY MATERIAL

The scan of the target's position along the laser propagation axis is presented in more detail, as this ‘defocus’ directly affects the on-target laser intensity and is identified as a dominant source of shot-to-shot fluctuations in the recorded ion signals. The zero position in Figure 4 denotes the best focus position obtained after the initial focus optimisation using a deformable mirror. From this reference, the target is translated in 50 µm increments both upstream and downstream along the laser propagation axis. At every position, 10 shots on target and 10 dark images are recorded, the latter being required for the background correction of the camera images.

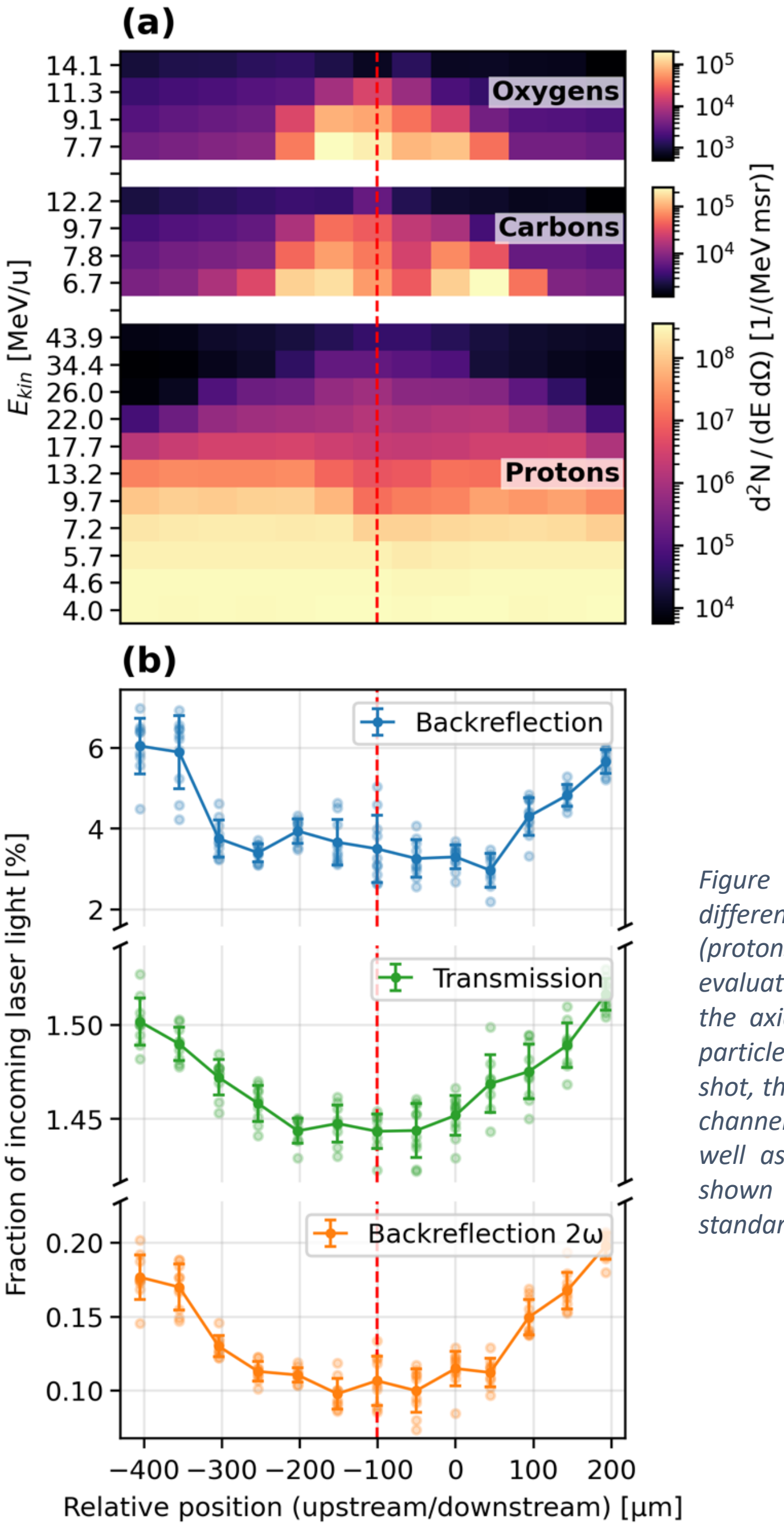

*Figure 4: Target defocus scan. Panel (a) displays the differential particle number of three distinct ion species (protons, carbon and oxygen ions) impinging on the different evaluation regions on the RadEye detector as a function of the axial target position. Each entry shows the average particle yield from 10 consecutive shots on target. For each shot, the fraction of the incoming light converted into three channels (backreflected and transmitted fundamental as well as backreflected second-harmonic) is recorded and shown in panel (b). The error bars correspond to the standard deviation, and the mean is plotted as a solid line.*

Figure 4 (a) shows the differential ion number measured in the individual evaluation regions of the RadEye detector as a function of the relative target position. Each row corresponds to a single evaluation bin and is labelled by the average particle energy. The oxygen ions show a clear optimum at -100 µm over all energy bins. This shifted optimum is attributed to a systematic offset between the wavefront sensor reference and the true focal plane. Conversely, the lower energy carbon ions exhibit a slight dip at this position, which vanishes in the higher energy bins. A similar phenomenon can be observed in the proton spectra: The highest energetic protons exhibit a prominent and symmetric peak around the optimum at -100 µm, which gradually broadens for lower proton energies. At 17.7 MeV, the proton number plateaus, which indicates that the accelerator output is almost independent of the focus position. For even lower proton energies, the differential particle numbers increase with larger offsets such that a minimum can be observed at the -100 µm upstream position. The reason for this is that the lower energetic protons originate from regions of comparatively low intensity, whose area grows as the target is moved out of focus. In contrast, the most energetic protons are generated only in the high-intensity core of the laser beam, and their yield follows the reduction of the peak intensity. A similar mechanism is likely to account for the analogous dip observed in the low-energy carbon bins. The proton evaluation bins below 7.2 MeV are saturated for all relative target positions.

Figure 4 (b) shows the fraction of incident laser energy contained in three channels, the specularly reflected fundamental, the transmitted fundamental, and the second harmonic of the reflected light. All three channels exhibit a minimum at the defocus position, where the recorded ion signal is highest, which suggests their use as non-invasive indicators of acceleration performance. At this optimum, the reflected fundamental carries the largest fraction of about $3.5 \pm 0.8$ %, followed by the transmitted fundamental at $1.44 \pm 0.01$ % and the second harmonic at $0.10 \pm 0.02$ %. Energy conservation gives an upper limit for the laser absorption, $A \leq 1 - T - R$, as diffusely scattered light outside the screens is not captured. The absorption limit A is highest at this defocus position and comparable to values reported in similar interaction regimes [28], which underlines the interpretation of R (reflection) and T (transmission) as performance indicators. The small relative uncertainty of the transmitted light reflects the target thickness used here, which is large enough that transmission remains almost constant from shot to shot. Since the reflected portion of the laser beam is sensitive to the turbulent plasma dynamics at the target front surface, these two channels show larger relative fluctuations.

## FUNDING

This work was supported by the Software Campus program of the German Federal Ministry of Education and Research (BMBF) under grant no. 01IS17048 and 16IS24028, and by the Centre for Advanced Laser Applications (CALA). JL acknowledges the support of the German Research Foundation (DFG) under Grant No. 491853809. SG and FS acknowledge the support of the DFG under Grant No. 558546291. TP acknowledges the support of the DFG under Grant No. 416702141. LRH and XC acknowledge the support from the China Scholarship Council within the joint LMU-CSC program. AKS was supported by GSI within the R&D project GSI-LMSCH2025 with the Ludwig-Maximilians-Universität München.

## ACKNOWLEDGEMENTS

We thank the technical and scientific staff at the Centre for Advanced Laser Applications (CALA), in particular Stefan Karsch, Gregor Schilling, Oliver Gosau and Nikolce Gjotev, for their support in operating and maintaining the ATLAS 3000 laser and the experimental infrastructure.

## COMPETING INTEREST

The authors declare no competing interests.